\documentclass[10pt]{article}
\usepackage[T1]{fontenc}
\usepackage[utf8]{inputenc}
\usepackage{arxiv}
\usepackage{amsmath,amsthm}
\usepackage{newtxtext,newtxmath}
\usepackage{microtype,booktabs,tabularx,array}
\usepackage[table]{xcolor}
\usepackage{tikz}
\usetikzlibrary{arrows.meta,positioning,calc}
\usepackage[numbers,sort&compress]{natbib}
\usepackage{xurl}
\definecolor{ink}{HTML}{173E54}
\definecolor{sea}{HTML}{15615D}
\usepackage[unicode,colorlinks,linkcolor=ink,citecolor=sea,urlcolor=ink,
  pdftitle={SoK: Economics for Decentralization},pdfauthor={Zishuo Zhao},
  pdfsubject={A working draft on information, incentives and decision rights}]{hyperref}
\newtheorem{proposition}{Proposition}
\newcommand{\E}{\mathbb{E}}

\newcommand{\TV}{\mathrm{TV}}
\newcommand{\D}{\mathcal{D}}
\newcommand{\Prob}{\mathbb{P}}
\newcommand{\given}{\,\vert\,}
\newcolumntype{L}[1]{>{\raggedright\arraybackslash}p{#1}}
\newcolumntype{Y}{>{\raggedright\arraybackslash}X}
\newcommand{\tabstyle}{\small\setlength{\tabcolsep}{5pt}\renewcommand{\arraystretch}{1.21}}
\renewcommand{\shorttitle}{\small\scshape Economics for Decentralization}
\renewcommand{\headeright}{Working draft}
\renewcommand{\undertitle}{Information, incentives, and decision rights}

\title{SoK: Economics for Decentralization}
\author{Zishuo Zhao\\[3pt]
\normalfont T'AIMER Lab, Fintech Thrust, HKUST(GZ)\\[2pt]
\normalfont\small\href{mailto:zishuozhao@hkust-gz.edu.cn}{\texttt{zishuozhao@hkust-gz.edu.cn}}}
\date{December 28, 2026}

\begin{document}
\raggedbottom
\maketitle
\begin{abstract}
Why would people choose to disperse authority, and why might the same people subsequently entrust it to a few? We study decentralization as a choice of institutions in which the distribution of knowledge, the incentives to act on it, and the allocation of control are jointly determined. An arrangement that makes good use of existing knowledge may give people little reason to acquire that knowledge in the first place. Drawing on organizational economics and mechanism design, we follow this tension through blockchain markets, data markets, and decentralized artificial intelligence. We compare who can submit a contribution, who determines its value, and what evidence entitles its provider to payment. Access to order flow can concentrate block construction even when proposal rights are widely distributed. The order in which data arrive can determine who receives credit for a model's improvement. And the value of a right to challenge a computation depends on the market for getting that challenge heard. These connections suggest how to assess which choices people will retain once they are free to delegate, pool resources and learn from one another.
\end{abstract}

\section{Introduction}

What do we mean when we say that we would like to decentralize something? Part of the appeal seems to lie in the freedom we would each have to decide for ourselves. Part of it lies in what we might be able to do together precisely because no one among us is in a position to decide for everyone else. It is less obvious how far these two aspirations are compatible. If we are free to choose whom to rely on, we may all choose the same person.

There is an economic question even in the particularly fortunate case in which that person would act in our common interest. How would she come to know what to do? Much of the knowledge on which a good decision depends is dispersed, and some of it will only be acquired by people who expect to have a say in the decision. By the time we learn who is best informed, the prospect of being able to decide may already have determined who became informed.

This dependence runs in both directions. The difficulty of communicating what one knows can be a reason to grant discretion. It may also make it hard for others to tell whose interests that discretion served. The prospect of being overruled can discourage initiative. Yet retaining the right to overrule someone can be what makes us willing to entrust her with a decision in the first place. How much of the value of local discretion can we retain if we also wish to limit the power that comes with it?

Our starting point is a question about institutions. \emph{Under what conditions is it desirable to disperse authority, how much of that dispersion is feasible, and how much of it would the people concerned choose to sustain?} Each part admits a different answer. A welfare comparison requires an alternative institution. A feasibility claim requires an account of information, communication, commitment and incentives. Persistence depends on what people are free to change after the institution has been put in place.

\subsection{What is being decentralized?}\label{sec:scope}

How can we use knowledge that no one possesses in its entirety \citep{hayek}? One approach compares the size of the message spaces required to achieve a social objective with only local information \citep{messages,hierarchy}. Another asks how independently the various centers of decision making act in practice \citep{ostrom}.

The location of knowledge, the right to decide, and the ability to make a decision effective can differ even within a single institution. One may retain a right, delegate its exercise, and rely on a third party for the information on which to act. Dispersion in one of these respects implies little about the others. For a blockchain this raises two prior questions. At which layer could a group exercise control \citep{strata}? Once the relevant resource has been identified, how should we attribute it to entities over time \citep{measurement}? A concentration estimate can change when either the attribution or the observation period changes. The economic question we pursue is how a particular distribution comes about and what would change if a different distribution could be sustained.

We compare theoretical results and institutional designs by identifying the choice each leaves to a participant, the information she has when she makes it, and the alternatives she can exercise. We use results from organizational economics to vary the allocation of authority and results from mechanism design to vary what can be communicated and enforced. Decentralized protocols make it possible to follow the same decision through to implementation. In particular, they force us to specify who will perform a service that an abstract mechanism can take for granted. We distinguish the operations a protocol permits, the conduct an equilibrium supports, and the behavior an empirical study observes. Our selection emphasizes work that makes one of these comparisons possible, including impossibility results, protocol designs and measurements of participation.

\begin{table}[t]
\caption{Different senses in which a decision can be decentralized. The last column specifies what would have to change for the distinction to matter economically.}
\label{tab:map}
\centering\tabstyle
\begin{tabularx}{\linewidth}{@{}L{.2\linewidth}YY@{}}
\toprule
\textbf{Object} & \textbf{Where to locate it} & \textbf{Counterfactual}\\
\midrule
Knowledge & Who can learn something the others do not already know? & If the right to decide moved, who would still acquire and share that knowledge?\\
Authority & Who can choose, veto, or revise an action? & If interests diverged, whose preferred action would prevail?\\
Implementation & Who admits inputs and makes an outcome effective? & Could this party exclude a participant or alter an outcome without consequence?\\
Independence & Whose consent, information, or continued service is indispensable? & If a common provider withdrew, which participants could still act on their own?\\
\bottomrule
\end{tabularx}
\end{table}

\subsection{The unit of comparison}\label{sec:notation}

Following \citet{hurwicz}, we distinguish the actions prescribed by a rule from those that are actually feasible, including for anyone charged with enforcing the rule. Fix a social objective, a population, and an environment $\theta$. A proposed institution assigns decision rights, specifies the information reaching each decision maker, and determines which consequences can be enforced. Let $I_i$ denote the information of agent $i$ at a decision, $\sigma$ the proposed conduct of all parties, and $\D_i(I_i)$ the alternatives available to $i$. A useful starting point for a comparison is the collection of inequalities
\begin{equation}\label{eq:ic}
 \E_\theta\!\left[u_i(\sigma)-u_i(d_i,\sigma_{-i})\given I_i\right]\geq 0,
 \qquad d_i\in\D_i(I_i).
\end{equation}
Here each term uses the outcome law induced by its own strategy, starting from the stated information set. Utilities include the costs of the decisions still to be made. A deviation chosen before a signal is acquired must be feasible without that signal. For a coalition with transferable utility one may instead compare the sum of the members' payoffs, subject to their ability to coordinate and share information. Such a comparison requires a model of the coalition.

Equation~\eqref{eq:ic} is deliberately incomplete until the information, alternatives, and quantifiers have been supplied. An interim inequality integrates over unresolved uncertainty conditional on an agent's type. Dominance requires the relevant comparison against every admissible behavior of others. A dynamic inequality includes induced continuation payoffs. Even if all these inequalities hold for a proposed profile, other equilibria can have quite different outcomes. Protocol correctness and statistical accuracy have their own objects of comparison.

We first establish an institutional benchmark (Section~\ref{sec:comparison}) and follow the production of a model service across markets for data, computation and block space (Section~\ref{sec:applications}). The same set of decisions leads to five lines of inquiry. Can a market credibly allocate a scarce resource (Section~\ref{sec:allocation})? Who will acquire and disclose the information on which a decision depends (Section~\ref{sec:verification})? Which commitments become feasible when a proof can determine a transfer (Section~\ref{sec:proof})? How can a rule adapt when its participants supply the observations (Section~\ref{sec:dynamic})? And how much independent judgment survives aggregation and delegation (Section~\ref{sec:vote})? Section~\ref{sec:discussion} draws out their common implications.

\section{Relative to which institution?}\label{sec:comparison}

It is tempting to begin with a social objective and ask how close a decentralized institution can come to attaining it. The answer measures a loss relative to an ideal. To learn whether decentralization is desirable we also need to know which of the difficulties a more centralized institution would face, and which of them it might make worse.

\subsection{The informational benchmark}

Fix the population, preferences, prior and available resources. Let $\mathcal{F}(R)$ be the set of outcome distributions attainable under an assignment of rights $R$, including any real costs of communication, information acquisition and enforcement in the outcome. Fix an equilibrium concept and, for the moment, admit a distribution if \emph{some} equilibrium induces it. For an objective $w$ a natural comparison is
\begin{equation}\label{eq:welfare}
  V(R')-V(R),\qquad
  V(R)=\sup_{\mu\in\mathcal{F}(R)}\E_\mu[w].
\end{equation}
A requirement that every equilibrium achieve a given welfare level changes this benchmark. So does a restriction on whose consent is required. If the ability to decide for oneself has intrinsic value, it belongs in the objective or among the constraints. It cannot be inferred from the distribution of material outcomes alone.

Why might the difference in~\eqref{eq:welfare} have a particular sign? Suppose a trusted center can commit, privately collect all types at no cost, simulate the equilibrium strategies in a decentralized arrangement, and enforce the resulting outcomes. In a static private-information environment with unilateral deviations, a false type report to the simulator is equivalent to imitating the strategy of that type. The original equilibrium already rules out a profitable imitation. This is the logic of the revelation principle \citep[Lemma~1]{revelation}. Whenever the simulation is feasible at the same resource cost, the center can attain the selected outcome. An advantage for decentralization must then come from a feature left out of the simulation or from a preference over how the decision is reached \citep{hierarchy}.

Even this center faces limits. Consider bilateral trade between risk-neutral parties with independent private values drawn from densities positive on intervals whose interiors overlap. With voluntary interim participation and no expected outside subsidy, no Bayesian incentive-compatible mechanism can guarantee ex post efficiency \citep[Cor.~1]{trade}. This loss would remain even if the parties agreed on a perfectly reliable intermediary. Attributing the entire distance from efficient trade to the absence of such an intermediary would therefore overstate its value.

\subsection{When information is privately held}

The simulation takes the information to be elicited as given. Relax just the ability to commit to an arbitrary response to a message. A better-informed party may now have to persuade the person who holds the decision right. Transferring that right changes both whose preferences prevail and what needs to be communicated.

In a particularly transparent comparison, a principal's ideal action is $s$, an informed agent's is $s+b$, and $s$ is uniform on $[-L,L]$. With quadratic losses and $b\geq 0$, delegating the decision costs the principal $b^2$. Retaining it requires interpreting a strategically chosen, costless message. The more the parties disagree, the coarser the information the principal can obtain. In the binary choice between unrestricted delegation and control after communication, \citet[Prop.~2 and Cor.~1]{dessein} finds delegation weakly preferable for $b\leq L/\sqrt{3}$. This includes the range in which informative communication is possible. Permitting the principal to restrict the agent to a menu of actions would change the comparison.

When several decisions must fit together, decentralization can create a need for more communication. It also changes the incentives of those who communicate. In the two-division model of \citet{coordination}, managers can communicate with a common superior or directly with one another. As coordination becomes more important, horizontal communication improves while communication to the superior deteriorates. With independent uniform local states, quadratic losses, and a sufficiently small positive bias toward one's own division, decentralized decisions yield higher expected profits for every positive finite weight on coordination when each structure uses the communication equilibrium that maximizes its expected profit. The superior coordinates the decisions more closely. To evaluate it one must also account for what the managers choose to convey.

\subsection{When information must be acquired}

Now move the comparison back one date. An agent has an opportunity to discover a project. If an informed principal will overrule her, the return to discovery depends on the chance that the principal will remain uninformed. In the basic model of \citet{authority}, with the principal in control, this marginal return is $(1-E)b_A$, where $E$ is the principal's probability of becoming informed and $b_A$ is the agent's benefit from her preferred project. In their interior solution, delegation increases the agent's initiative and reduces the principal's effort. The person who formally decides and the person whose information determines the choice can thus be different. Giving the latter formal authority changes the information that both will acquire.

A related distinction arises when the parties can bargain efficiently after uncertainty is resolved. In \citet{ownership}, control over uses of assets left unspecified by contract determines what each party can do if bargaining fails. These fallback positions affect the share of the surplus each expects from investing in the relationship. An allocation of ownership can change investment even when the parties always renegotiate to an efficient use of the assets. Observing who uses an asset on the equilibrium path may tell us little about the value of owning it.

These comparisons distinguish three reasons to place a decision locally. The person there may know more, may communicate poorly with a distant decision maker, or may have more reason to become informed if given authority. They predict different consequences of a reduction in communication costs. Cheaper transmission helps when messages were costly to send. It can leave strategic withholding intact. And if the principal uses easier access to intervene more often, the agent may learn less in the first place.

The remaining question is how to make the chosen allocation of rights effective. In the simulation argument a center could receive a message without taking advantage of it. In the delegation argument a principal could give up a decision right. Both assumptions concern a party whose compliance we have yet to explain.

\section{Blockchains, data markets, and decentralized AI}\label{sec:applications}

A market for a model's predictions is also, indirectly, a market for some of the knowledge used to train it. A customer can pay for an answer without knowing whose observations made it possible. The party who supplied those observations may have no way of learning whether they were used, let alone what they were worth. How far can the gains from a useful prediction travel back to the people whose decisions made it possible?

\begin{figure}[htbp]
\centering
\begin{tikzpicture}[
    x=\linewidth,y=1cm,font=\small,
    stage/.style={draw=ink!45,line width=.45pt,fill=ink!3,align=center,
                  text width=.275\linewidth,minimum height=1.52cm,inner sep=2pt},
    flow/.style={-{Stealth[length=4.5pt,width=4pt]},draw=ink,line width=.65pt},
    down/.style={-{Stealth[length=4.5pt,width=4pt]},draw=sea,line width=.75pt},
    record/.style={font=\footnotesize,align=center,fill=white,text=sea,
                   inner xsep=3pt,inner ysep=2pt}]
\node[stage] (data) at (.155,0)
    {\textbf{Data access}\\[2pt]Who may use the data,\\and for what task?};
\node[stage] (training) at (.50,0)
    {\textbf{Training}\\[2pt]Whose updates improve\\the model?};
\node[stage] (service) at (.845,0)
    {\textbf{Inference}\\[2pt]Which result qualifies\\for payment?};
\draw[flow] (data.east) -- (training.west);
\draw[flow] (training.east) -- (service.west);
\path[fill=sea!6,draw=sea!55,line width=.45pt] (.012,-2.08) rectangle (.988,-3.25);
\node[align=center] at (.5,-2.665)
    {\textbf{\textcolor{sea}{Blockchain settlement}}\\[2pt]
     Who can get an order, a contribution, or an objection recorded in time?};
\draw[down] (data.south) -- node[record]{Access order\\Ocean Protocol} (.155,-2.08);
\draw[down] (training.south) -- node[record]{Weights and evidence\\martFL} (.50,-2.08);
\draw[down] (service.south) -- node[record]{Claim or proof\\opML or zkML} (.845,-2.08);
\end{tikzpicture}
\caption{Decision rights along the production of a model service. Horizontal arrows follow the use of an input. Vertical arrows show records that can enter settlement. The systems illustrate separate design choices \citep{ocean,martfl,opml,zkml}. A proof can also be checked off chain.}
\label{fig:workflow}
\end{figure}
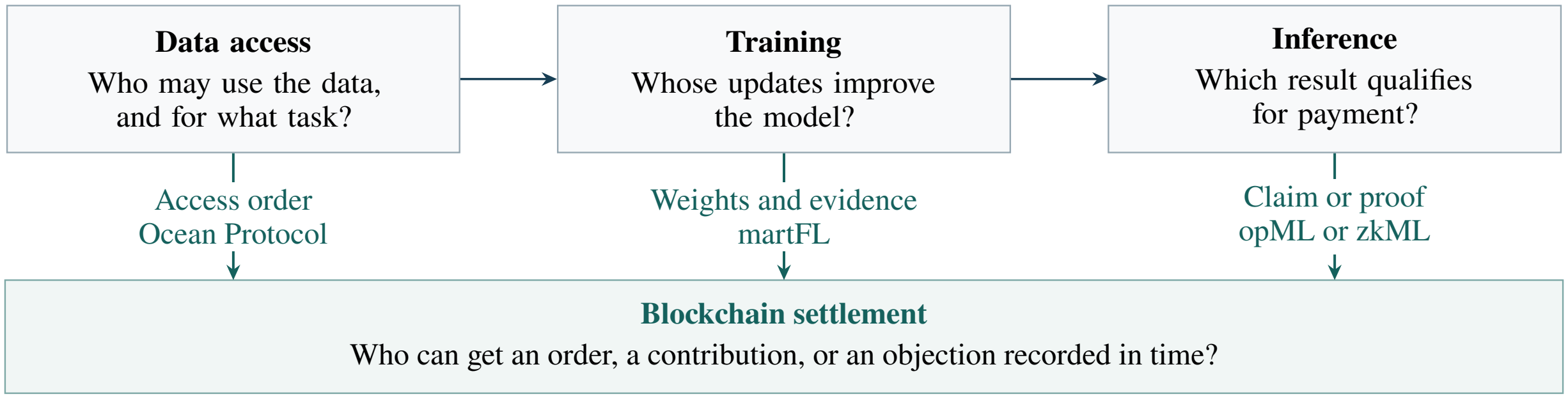

We use decentralized AI (DeAI) to study how authority over data, training, evaluation and the provision of a model service can be divided among parties who can act in their own interests. Following the lifecycle perspective of \citet[Sec.~III]{lui}, we distinguish the choice of a task, the preparation of inputs, the production of a model, and its subsequent use. Figure~\ref{fig:workflow} follows the economic decisions within a given task. A blockchain plays two roles here. It can provide the common record on which separate parties settle their claims. Access to that record is itself a scarce service supplied by a market.

\subsection{Block space and the right to be heard}\label{sec:blocks}

Suppose the parties agree to honor a claim unless evidence to the contrary arrives by a deadline. Their arrangement gives someone with contrary evidence a valuable right. Whether the right can be exercised depends on the market through which the evidence must pass. A fee rule helps ration the capacity of a block. A separate set of decisions determines which requests reach the producer and in what order they enter the block.

Ethereum's proposer--builder separation makes the division of these decisions particularly clear. A validator can outsource the search for a valuable ordering of transactions. With MEV-Boost, specialized builders construct blocks and bid for the opportunity to supply one. Relays hold the payload while the proposer considers a bid and signs a header. This arrangement lets a proposer benefit from the builder's work without first acquiring the information and expertise needed to perform it \citep{pbs}. It also gives builders a reason to compete for transactions that their rivals cannot see. The distribution of proposal rights alone tells us little about the resulting distribution of discretion over contents.

\citet{builders} find that three builders produced about $80\%$ of the MEV-Boost blocks in their sample from October 2023 through March 2024. Builders with more diverse sources of order flow by value also tended to have higher market shares. A different margin matters even conditional on winning. If an intermediary can withhold valuable transactions, its alternative to accepting a proposed division of revenue improves. \citet{rents} formalize this bargaining argument and relate the value of private transactions to the fraction of block revenue the builder retains. The two measurements answer different questions. One concerns who gets to construct the block, the other who captures the gains from doing so. Neither the concentration estimate nor the association with order flow measures the probability of timely inclusion for a particular challenger.

\subsection{Data markets and the object of trade}\label{sec:data}

A customer might buy a copy of a dataset, permission to run a particular analysis, or a model trained with the data. These transactions can yield the same prediction today and leave the parties with quite different alternatives tomorrow. A buyer who receives a copy can use it to ask a new question. A buyer who receives the result of an approved computation may have to negotiate again. The difference matters both to the seller's future bargaining position and to the privacy of the people described in the data.

\paragraph{Access and reuse.}
With Compute-to-Data, Ocean Protocol lets a buyer order a computation where the data reside. A consumer selects a dataset, an algorithm and a compute environment. The provider checks the corresponding orders on the blockchain before an operator schedules the job and returns its results \citep{ocean}. The consumer can obtain the result without taking custody of the raw dataset. The provider checks admission and the operator controls execution. The choice of outputs limits what information can leave the environment.

Dealer takes a different object to market. A broker sells models at different privacy levels and compensates data owners using measures of their contribution and privacy sensitivity \citep[Secs.~4.1--4.2]{dealer}. The broker can coordinate training, pricing and compensation because it is trusted with raw data and the model assumes honest participants. Replacing it requires specifying who can perform each of these functions, including who may use a record again when a second buyer arrives.

\paragraph{The price of a disclosure.}
An individual can withhold her own record and still be affected by a sale. In the model of \citet{toomuchdata}, noisy observations of correlated types help the buyer infer something about nonsellers. Once others have shared, the additional privacy loss from selling one's own observation can fall. This can lower the price necessary to induce further sales. With correlation across low- and high-privacy-cost groups and sufficiently high costs in the latter group, equilibrium sharing can be excessive. A market that pays every willing seller her reservation price can therefore leave part of the cost of a transaction outside the transaction.

\paragraph{The price of an improvement.}
A buyer can value a reduction in prediction error without knowing which features produce it. \citet{datamarket} let a buyer bid a value per unit of predictive improvement. Monotonicity of the allocation in that bid permits a truthful payment rule in their single-parameter environment. A seller faces a different decision. She may be able to submit the same feature several times and claim a larger share of the proceeds. Under their assumptions on similarity and replication, discounting similar contributions offers approximate protection at the cost of leaving some revenue undistributed. Even after the buyer's value is known, dividing it among the suppliers is a mechanism design problem.

\subsection{Training and the allocation of credit}\label{sec:credit}

What does it mean to say that a record improved a model? Let $v(S)$ be the expected performance of a specified learning procedure using contributions in $S$, evaluated on a fixed population. The gain from adding $i$ is
\begin{equation}\label{eq:marginal}
   \Delta_i(S)=v(S\cup\{i\})-v(S).
\end{equation}
Most of the economics is in the choice of $S$. It determines which alternatives the evaluator credits the other contributors with having supplied.

\citet{datashapley} average~\eqref{eq:marginal} over the sets preceding $i$ in a uniformly random ordering. Under the usual normalization this gives the Shapley allocation and accounts for complementarity and substitution. Repeated retraining makes exact evaluation costly, motivating their sampling and approximation procedures. The choice of learning algorithm and test population remains consequential even with exact computation.

A bounty for sequential contributions answers a different question. In the unit-bounty calculation of \citet[Eq.~1]{harris}, the sponsor commits to a test set and the net reward for update $t$ is the reduction in loss from $h_{t-1}$ to $h_t$ on that set. Improvements telescope, so the total net reward depends on the initial and final losses. Its distribution depends on the path. A contribution that increases the loss can cost its author part of her stake.

\paragraph{What ordering is worth.}
To isolate this distinction, suppose two sources $a,b$ are perfect substitutes for a given task, with $v(\varnothing)=0$ and $v(\{a\})=v(\{b\})=v(\{a,b\})=1$. Under a sequential improvement rule, the first source receives one and the second zero. Averaging over orders assigns each one half. Removing either source from the full set changes performance by zero. All three calculations use the same data and the same evaluation function.

Suppose now that ledger order determines priority under the sequential rule. Raising the probability of coming first from $p$ to $p'$ is worth $p'-p$ to a supplier in these units, even though predictive performance is unchanged. Some of the reward for producing useful information can then accrue to the party selling priority. Averaging over orders removes that particular gain given a fixed set of contributors. It leaves the incentive to change the set. If one of the two suppliers can enter twice under distinct identities, the same ordering average now gives her two thirds. This simple comparison links the market for block space to the replication problem in a data market.

\subsection{From a contribution to a service}

In federated learning, a provider can submit a local model update while keeping the underlying observations at home. An aggregator can still decide which updates enter and what they are worth. In inference, a user can specify a model and input and ask whether the promised computation actually produced the output. In either case a party can dispute the delivery of a service. The more difficult question is often what was promised.

A proof that an update received a specified weight could justify a payment under a training contract. A buyer interested in predictive accuracy would also want to know why that weight was appropriate. Likewise, faithful execution at inference time leaves open how the model was selected. Table~\ref{tab:fields} brings these questions together. Each row starts with a decision in an application, identifies what a particular mechanism changes, and asks which decision still lies outside that guarantee.

\begin{table}[htbp]
\caption{How the same application gives rise to different mechanism design problems. The last column identifies a decision the mechanism still relies on.}
\label{tab:fields}
\centering\tabstyle
\begin{tabularx}{\linewidth}{@{}L{.24\linewidth}YY@{}}
\toprule
\textbf{Problem} & \textbf{What the mechanism changes} & \textbf{Where the difficulty moves}\\
\midrule
Who controls the order of entry? (\S\ref{sec:allocation}) &
Commitments and broadcast limit an auctioneer's ability to tailor outcomes to private bids \citep{credible,broadcast}. &
A builder can still influence which requests enter a block. With sequential data rewards, changing their order can redistribute credit \citep{pbs,harris}.\\
\addlinespace[2pt]
Who will check an honest training run? (\S\ref{sec:verification}) &
Observable flags in a valid trace can reward replay even when misconduct is rare \citep{itt,pol}. &
Access to another verifier's result can make earning the reward cheaper than checking independently.\\
\addlinespace[2pt]
Which disagreement changes a payment? (\S\ref{sec:proof}) &
A proof can settle a disputed operation or tie a supplier's payment to the weights used in aggregation \citep{zkopml,martfl}. &
A challenger must still discover a discrepancy. A supplier can still question the choice of weights.\\
\addlinespace[2pt]
How should terms change with demand or beliefs? (\S\ref{sec:dynamic}) &
Observed utilization updates the base fee. Peer reports can inform the next payment rule \citep{eip,adaptive}. &
A participant who returns may value the influence of today's action on tomorrow's terms.\\
\addlinespace[2pt]
Whose judgment enters a collective decision? (\S\ref{sec:vote}) &
Committee selection can amplify a small advantage in independent assessments. Inclusive aggregation protects delivery \citep{scaling,iniva}. &
Many votes can share a source. Rare pivotality may discourage acquiring information in the first place \citep{committee}.\\
\bottomrule
\end{tabularx}
\end{table}

\section{Credible auctions and transaction fee mechanisms}\label{sec:allocation}

An institution can distribute the right to choose while leaving the admission of choices to a single party. Even with a completely specified decision rule, someone may have to collect the messages on which it acts, decide whether a message arrived in time, and make the outcome effective. A party with discretion at any of these points may be able to choose among several outcomes that all appear consistent with the rule.

\subsection{Who can tell that a decision was changed?}

A useful way of isolating this discretion is to ask what each participant would have to observe in order to object. The incentive constraint for a bidder holds the allocation and payment rules fixed. The information elicited by an auction can itself make a departure from the rule attractive to the seller. A bidder may see too little to tell that the seller departed from it.

In the private communication model of \citet{credible}, a deviation is safe for the auctioneer if what each bidder observes can be explained to that bidder by some legitimate play. Different bidders may require different explanations. Credibility asks whether any such deviation is profitable. In their class of optimal auctions with symmetric independent private values and payments only by winners, the first-price auction is the unique credible static auction and the ascending auction the unique credible strategy-proof one, subject to the paper's equivalence and regularity conditions. The order in which information is revealed matters even if the intended allocations agree.

This observation gives a reason to care about the organization of communication. With censorship-resistant public broadcast, an auctioneer cannot privately suppress, delay, or alter a genuine message in the channel. \citet{broadcast} show how commitments and broadcast together expand the scope for credible, strategy-proof, optimal two-round auctions. Applying this result to a ledger requires care. A message can be publicly visible once included even though a producer has discretion over inclusion. If access to the channel is scarce, the right to use the channel becomes an allocation problem.

A formally similar difficulty arises when many votes must be combined into a single record. A party aggregating votes can sometimes omit a contribution without invalidating the aggregate. Iniva uses alternative delivery paths and rewards for including votes to discourage omission under restrictions on the share of participants able to coordinate and the deviations available to them \citep{iniva}. Here it is the admission of a vote that needs protection. The quality of the judgment behind it depends on a different decision. We return to the incentive to form that judgment in Section~\ref{sec:vote}.

\subsection{Who is entitled to the revenue?}

When the implementer receives some of the surplus, we also have to ask which of the parties could profit by redistributing it among themselves. Bitcoin helps finance block production by assigning the fees from included transactions to the miner \citep[Sec.~6]{bitcoin}. Thus the party entrusted with implementing a sale of block space has a financial interest in who is served. A pricing rule can reduce a user's gain from manipulating a bid while leaving substantial discretion with the producer. In the monopolistic price mechanism, a revenue-maximizing uniform price determines whom to serve. For i.i.d.\ values, \citet{yao} shows that the expected discount ratio of a representative user vanishes as the market grows. The average over users is essential. A bound on the most advantageous deviation at every realized bid profile is a different requirement.

\citet{roughgarden} separates user incentives from those of a myopic miner and from the scope for off-chain agreements. The miner can select transactions and introduce bids of its own. An agreement can redistribute surplus between users and the producer. Which departures benefit the parties jointly depends on who receives the fees, how much is burned, and which users can participate in the agreement. In particular, an off-chain agreement benchmark involving the users collectively cannot be substituted for a constraint on every small coalition.

The resulting difference in quantifiers is especially instructive. In the model of \citet[Secs.~4.3--4.5]{chungshi}, dominant-strategy user incentive compatibility and resistance to a side contract between the miner and even one user imply zero miner revenue. Finite capacity gives a further impossibility of nontrivial confirmation under those requirements. Informally, compare a change in the bid of a single user twice. Individual truthfulness disciplines how her expected payment changes with her allocation probability. Applying truthfulness to the joint utility of that user and the miner disciplines the same payment \emph{net of miner revenue}. Requiring both comparisons pointwise eliminates the variation in revenue on which the seller would have relied.

\citet{bayes} change the first comparison. In their sealed-bid model a user chooses her bid without observing the other bids. A perturbation to the user's expected charge at bid profile $b$ can depend on the other bids, as long as its conditional expectation preserves the relevant interim incentives. To see the freedom this creates, let $x_i(b)$ be an allocation probability and $p_i(b)$ an expected charge inclusive of the possibility of losing. Holding $x_i$ fixed, any adjustment $h_i$ satisfying
\begin{equation}\label{eq:perturb}
  \E_{V_{-i}}\!\left[h_i(z,V_{-i})\right]=0
  \qquad\text{for each possible bid }z
\end{equation}
leaves the expected utility of every bid unchanged under independent values and truthful opponents. At a realized profile the same adjustment can be nonzero. If the rule changes the miner's revenue in tandem, this freedom can help satisfy the pointwise coalition comparison. Equation~\eqref{eq:perturb} alone gives no guarantee of feasibility, budget balance, or coalition resistance.

The auxiliary mechanism construction in \citet[Thm.~4]{bayes} combines Bayesian user truthfulness with ex post protection against collusion with one user under the specified bidding protocol. For a fixed nondegenerate distribution of bounded i.i.d.\ values and sufficiently many bidders relative to capacity, the revenue guarantee is a constant fraction of the benchmark asymptotically. The timing of commitments fixes which other bids enter the comparison. Giving the producer discretion to revise that set after seeing bids changes the model. The paper separately studies manipulation of participation.

\subsection{What if a deviation costs the deviator nothing?}

A weak best response leaves the agent free to choose among payoff-equivalent actions. If a losing bidder can raise the winner's price and still lose, the bidder need not benefit in order for the winner to suffer. \citet{harm} study rational harm-proofness, which rules out specified harms to honest participants whenever the deviator is weakly better off. For finite capacity, the single-miner model cannot simultaneously deliver positive miner revenue, user and miner incentive compatibility, and the paper's coalition harm protection. Their randomized construction under committee-based secure computation changes who can implement a deviation. It is important to retain the committee assumptions when comparing the two results.

\subsection{Who controls access to proving capacity?}

The economic role of the implementer can itself be allocated by a market. In Proo$\varphi$, users submit proving tasks and provers supply capacity \citep{proofmarket}. The allocation and transfers address reports of value and cost. Actual delivery remains a subsequent decision. Collateral finances refunds for missing or incorrect proofs, and reported capacity raises issues beyond truthful cost reporting. A proof can establish delivery of a specified output. It says little about which requests were excluded from the market. For an inference service that must supply a proof by a deadline, an allocation of proving capacity can therefore be as consequential as the price of computation.

These comparisons identify two ways of conferring discretion. A party can decide which inputs the rule will see. She can also decide how to act after observing them. Publicity can constrain the former when publication is assured. Premature disclosure can enlarge the latter. A claim that transparency improves incentives consequently needs to identify the observer and the time at which the information becomes available. It must also explain who would incur the cost of using that information.

\section{Information elicitation and decentralized verification mechanisms}\label{sec:verification}

A data market can specify the value of a correct label more easily than it can tell whether a particular label is correct. A network buying a computation can specify the program to run more easily than it can afford to repeat every run. Both problems are acute when success depends on a second person independently acquiring information. What can we promise her in return for learning something we do not yet know?

\subsection{Paying for information before the answer is known}

Paying for an informative report offers a way to reward the acquisition of knowledge even when the report is unlikely to change a decision. For a decision maker facing a fixed environment, a more informative experiment in the sense of \citet{blackwell} weakly increases the gross value of the best decision. She can always reproduce the coarser experiment by randomizing. When another party chooses the experiment, a designer has to make it in that party's interest to acquire and use the information.

Suppose an agent can pay $c$ to observe $S$, report $r$, and receive $t(r,Y)$, where $Y$ is a reference observation whose law she cannot change by reporting. Hold others' conduct fixed. Let $m(s)$ be the intended report and assume the agent is risk neutral. Truthful reporting requires that $m(s)$ maximize $\E[t(r,Y)\given S=s]$ for each realized $s$. The value of the opportunity to observe $S$ before choosing $r$ is
\begin{equation}\label{eq:voi}
 V(t)=\E_S\!\left[\max_r \E[t(r,Y)\given S]\right]
       -\max_r\E[t(r,Y)].
\end{equation}
The second maximum permits the best uninformed report. Acquisition is optimal against that alternative if $V(t)\geq c$. If the agent can acquire a cheaper signal or copy a report, her outside option must be recomputed. Strict conditional preferences among reports can coexist with arbitrarily small $V(t)$.

In the peer-prediction method of \citet{miller}, an agent's observation implies a prediction of a peer's report under a common prior and truthful peer behavior. A proper scoring rule can make it optimal to communicate that prediction. The reference comes from another participant, so a designer must ask which alternative reporting profiles are also self-consistent. Paying for agreement alone can reward a convention that uses no information about the task.

A further difficulty arises if the agents know the information structure more precisely than the designer does. \citet{limits} ask when a \emph{single} rule can make truthful reporting a strict Bayes--Nash equilibrium for every admissible information structure. For i.i.d.\ tasks and finite reports, their characterization of scoring mechanisms uses power diagrams to separate the beliefs associated with different reports, subject to compatibility across peer marginals. Scoring an agent's tasks separately still permits using the peers' reports across tasks. For general mechanisms they obtain a necessary condition involving consistent strategies. Neither a characterization for separate scoring nor a necessary condition for general payments settles whether agents will acquire costly signals.

A different comparison becomes possible when the designer has occasional access to a trusted observation. \citet{spot} ask which spot-check rate a peer mechanism can match. The answer depends on the elicitation environment, the effort level at which incentives are evaluated, and the chosen metric. This makes the unit of comparison interpretable, provided these inputs travel with the reported rate. It also leads to an institutional question. Who will supply the trusted observation when the mechanism is used at scale?

For a market in human annotations, the distinction is particularly consequential. Paying a worker to predict how another worker will label an item can reward familiarity with a convention. A buyer may instead value the discovery of cases in which that convention fails. A trusted sample drawn mainly from routine items gives little evidence about effort on just those cases. The choice of reference affects which errors a market has an incentive to discover.

\subsection{Why a successful deterrent can undermine monitoring}\label{sec:flags}

Two mechanisms can suffer from insufficient verification for different reasons. In the consensus computer studied by \citet{dilemma}, validation takes time during which competitors can start work on the next block. In a dispute-based reward scheme, a diligent verifier may instead receive almost no reward because almost every claim is correct. Accelerating validation addresses an opportunity cost. It does not ensure a positive return to checking in the limit of rare errors.

Consider a risk-neutral verifier who chooses whether to inspect before seeing a claim's validity. Perfect inspection costs $c>0$. A bounty $B$ requires evidence of an invalid claim that only inspection can produce. Skipping inspection pays zero. If a fraction $p$ of claims are invalid, the gain from inspection is $pB-c$. For each fixed $p>0$ there exists a finite bounty sustaining inspection. No finite upper bound on the bounty works for all $p>0$. The order of the two quantifiers matters precisely when the goal is to drive $p$ down.

Proof of Sampling reduces the work duplicated across nodes by randomizing the assignment of recomputation \citep{sampling}. When disagreement can be arbitrated accurately, the chance of a check and the associated penalties can make incorrect submissions unattractive under the paper's assumptions on control of nodes and payoffs. A comparison of correct and incorrect outputs must be reconsidered if a deviation can produce the correct output at lower cost. The mechanism designer needs to decide whether she wants the output, the effort, or a source of evidence independent of the first producer.

\paragraph{Evidence that remains informative when the claim is valid.}
In the two-verifier mechanism of \citet{itt}, valid submissions can carry benign flags that a verifier may detect. Two verifiers' reports can consequently remain correlated even when violations disappear. For a fixed structure of signal errors, the designer chooses a payment matrix to separate truthful informed reporting, misreporting after inspection, and reporting without inspection. In the two-verifier construction, feasibility at zero cheating with slack extends to a neighborhood of zero under the specified signal conditions, including the relevant invertibility and detection assumptions. The payment matrix can be held fixed over that neighborhood. The neighborhood and payment scale can depend on the information structure. Allowing that structure to degenerate while the cheating rate falls would pose a further uniformity question.

\paragraph{Who produces the evidence?}
In the Proof-of-Learning (PoL) mechanism of \citet[Secs.~V--VI]{pol}, the trainer commits to designated stages of a valid training run that use alternative random seeds. Fix a deterministic stage rule before the verifier learns the stage label or observes earlier replay outcomes. With an honest prover and a correct quorum, a fraction $\eta$ of flagged stages, and replay cost $c$ in units of a flag reward, honest checking yields expected net utility $\eta-(1+\eta)c$ per sampled stage in those units. Every sampled stage requires a replay, and a flag requires one more. Under the parameter and quorum conditions of Theorem~5, for sufficiently rare cheating the honest rule earns positive expected utility and each specified deviation earns negative expected utility. The expectation averages over the sampled stage, prover behavior and protocol randomness. Private sharing of replay results would change the information available at the time of choice.

In both constructions the designer arranges for an informative observation to survive successful deterrence. The two-verifier mechanism uses another report as a reference. The training protocol gives the prover a role in creating and committing to the evidence. This difference determines whose behavior must be modeled if the evidence can be leaked or selectively supplied.

\subsection{What counts as correct inference?}\label{sec:optimistic}

\paragraph{Reducing the cost of an independent check.}
Autoregressive language models generate tokens in sequence. Once a full candidate output is available, VeriLLM uses prefill to check token positions in parallel \citep{verillm}. The asymmetry between generation and checking lowers a barrier to participation by verifiers. The analysis still relies on a global honest majority and re-verification. The price of a check matters to an individual considering whether to perform one. How independent those checks are depends on who joins and where they obtain their answers.

\paragraph{Optimistic verification.}
In opML a result can be accepted without routinely checking every step on chain. If a challenger disagrees, the parties narrow the disagreement to an instruction that the contract can adjudicate \citep{opml}. This economizes on routine on-chain work when disputes are rare. It presumes that someone can obtain the inputs, detect a discrepancy, and get a challenge included in time. It also presumes that the parties know what it means to disagree.

TAO addresses the last difficulty \citep{tao}. Floating-point computations on different hardware can produce different values even when both operators follow the intended procedure. An exact comparison could penalize an honest operator for the hardware she used. Operation-specific tolerances let the dispute rule accommodate numerical variation. A wider tolerance also admits a wider range of deviations. The choice therefore affects who can afford to supply inference and how precise a result a customer can insist on.

\paragraph{What a proof of inference establishes.}
A different design requires evidence of execution with the result. In zero-knowledge machine learning (zkML), a prover can establish an inference relation while keeping designated inputs private. The compiler of \citet[Secs.~4.2--4.4]{zkml} optimizes the representation of a neural network in a proving circuit. Its design can keep weights private with the architecture public. The guarantee concerns the relation encoded in the circuit. The correspondence with the source computation, the choice of model, and the quality of its predictions are separate questions. Whether a proof is required on every request or only in a dispute also changes who must invest in proving capacity.

\subsection{Can the same incentives work in different environments?}

The comparison between access to an occasional trusted observation and reliance on peers raises a question about robustness. A designer can reward a signal only if she knows how to interpret it. If two plausible environments call for opposite interpretations of the same evidence, each may allow a perfectly adequate payment scheme in isolation, while no single scheme works in both.

A buyer of a classification service can reward a predictor on the basis of observable outcomes \citep{delegated}. A buyer of generated text may face several cheaper alternatives to the promised service, each of which produces a different distribution of evaluation scores \citep{statcontracts}. In that setting the payment rule must distinguish the promised conduct from all of the alternatives at once. The choice of outcomes on which to condition pay can matter as much as the size of the payment.

For a risk-neutral agent, let $P_j$ and $Q_j$ be the distributions of contractible evidence with and without a prescribed action in comparison $j$. Write $c_j$ for the saving from deviating and $B$ for the available payment range. For one comparison, the greatest incentive advantage a transfer can create is $B\,\TV(P_j,Q_j)$, where $\TV$ denotes total variation distance. In a finite family of comparisons a common payment rule must also pass this test for every mixture of the comparisons. Signals that point in opposite directions can cancel in a mixture. Appendix~\ref{sec:information} shows why the mixture condition is also sufficient for these constraints.

This distinction bears on how much an institution must know about its participants. An informative record can be very valuable to a designer who knows its interpretation. An institution whose participants have different or changing beliefs must either find a rule that works across those beliefs or arrange to learn enough to tell them apart. If it learns from the people it pays, the prospect of influencing that learning can itself have value to them.

\section{ZK \texorpdfstring{$\times$}{x} OP and the interaction of cryptography and mechanism design}\label{sec:proof}

What can zero-knowledge proofs (ZK) and optimistic verification (OP) do for one another? An enforceable transfer must depend on evidence that the parties can present to whoever decides the outcome. One reason to develop a new proof is that it changes the set of such promises. The converse is just as interesting. Once a mechanism specifies which disagreement matters and what the parties stand to lose, we may need to prove much less than the whole computation.

\subsection{Which part of a computation is worth proving?}

Consider an inference provider who would like to be paid promptly and a buyer who would like to withhold payment for an incorrect result. Requiring a proof with every answer places a recurring burden on the provider. Accepting an answer after a period for objections places a recurring burden on someone who is prepared to check it. The technical alternatives in Section~\ref{sec:optimistic} make these different assignments possible. The economic comparison depends on what induces either party to incur the burden.

In zk-OPML, the provider stakes funds and a challenger posts a bond \citep[Sec.~4]{zkopml}. The parties locate a disputed operator and a zero-knowledge proof can settle the disagreement at that level. A failed defense can cost the provider its stake and a failed challenge can cost the challenger its bond. The objection determines when a proof is needed. The proof in turn determines which party can be penalized. Stopping at an operator changes the number of rounds and the duration for which capital is tied up. The procedure still needs someone to discover a reason to object.

\paragraph{What does a cheaper dispute buy?}
To isolate the role of block space, suppose a risk-neutral monitor can inspect perfectly for $m$. An invalid result occurs with probability $p$. Only inspection can uncover it. Filing then costs $d$ regardless of success, and the objection arrives in time with conditional probability $\alpha$. A timely, correct objection earns a net bounty $B$ before filing costs. With zero payoff from abstention and no reward on a valid result, the monitor's gain from inspecting and choosing optimally whether to file is
\begin{equation}\label{eq:entry}
    p\max\{\alpha B-d,0\}-m .
\end{equation}
Here $d$ can include the cost of tying up a bond. We abstract from errors of adjudication, competing claimants and penalties for lateness. Holding the other terms fixed, a positive inspection cost requires $B\geq (d+m/p)/\alpha$ for inspection to be weakly optimal when $p,\alpha>0$. Reducing $d$ by one unit raises the expected gain from inspection by at most $p$ units. A lower cost of producing evidence after a dispute need not sustain the search for discrepancies before one. And a blockchain that always settles a timely objection correctly can still be a poor venue for objections if access at the relevant deadline is uncertain.

\subsection{Can a monitor be paid when nothing goes wrong?}

Rollup watchtowers face the same problem as verifiers of training traces in Section~\ref{sec:flags}. Rewards contingent only on violations disappear as deterrence succeeds. Proof of Diligence changes the event on which a reward can be conditioned \citep[Secs.~4.1--4.2]{diligence}. A watchtower evaluates a verifiable random function on commitments derived from execution and state. The draw determines its eligibility for a bounty, including on valid executions. Other watchtowers can contest inconsistent claims.

Here verifiable randomness assigns eligibility. In zk-OPML a zero-knowledge proof adjudicates a disputed computation. The economic distinction matters. Paying on valid executions can change the term in~\eqref{eq:entry} that vanishes as $p$ falls. Whether it increases independent monitoring depends on the cheapest way of obtaining an eligible draw. The draw is specific to a key, while the execution on which several key holders rely could still have a common supplier. The independence assumptions of the reward analysis matter precisely at this point.

\subsection{What is a supplier entitled to be paid for?}\label{sec:billing}

The same issue arises on the other side of a market. A data supplier may fear that once the buyer has seen her contribution, the buyer will understate its usefulness. Consider two approaches to making the buyer's accounting enforceable.

In martFL, providers supply local model updates and the acquirer commits to selected providers and their aggregation weights. A trading contract holds the rewards and a deposit from the acquirer. Providers can then release their local models off chain. The acquirer supplies evidence of aggregation using the committed weights, with a sampling procedure to reduce proving costs \citep[Sec.~5 and Alg.~2]{martfl}. Payouts are tied to the weights. The evidence disciplines the use of a committed allocation. The economic suitability of the rule that selected those weights remains a separate question.

\citet{contribution} bring the evaluation itself into the contract. The aggregator samples a set of local models and measures the change in accuracy from removing a contributor. Proving the evaluations makes this randomized leave-one-out score checkable without evaluating every ordering in Section~\ref{sec:credit}. Eligible trainers receive a participation payment and positive contributions determine shares of a performance pool. The owner supplies the test data. Two perfectly executed assessments can therefore value the same update differently if they sample different peers or use different test populations.

The comparison suggests a way of deciding where to invest in verifiability. If a supplier worries that the announced weights will be ignored, evidence of faithful aggregation directly addresses her concern. If she worries that the buyer will choose a test population on which her data appear useless, even a proof of every evaluation leaves the choice she cares about in the buyer's hands. What the parties wish to contract on should guide what the proof establishes.

\section{Adaptive mechanism design for blockchains and decentralized AI}\label{sec:dynamic}

An institution may dispense with a party who knows demand or beliefs in advance by learning from its participants. This replaces a requirement on prior knowledge with a requirement on the process that generates the data. The two requirements are economically related. An agent who expects to participate again may value the influence of her report on the next decision as much as its effect on the present one.

\subsection{Prices, utilization and the information in demand}

There are several ways in which a mechanism can respond to history. In Uniswap v2 a trade changes the reserves and with them the marginal exchange rate offered to the next trader \citep{uniswap}. A constant-product rule lets liquidity providers offer a price at each reserve state without estimating a distribution of valuations. Informed traders still have a reason to trade against a pool whose price lags other markets. The rule determines how a trade moves the price and leaves the acquisition of outside price information to others. Learning a reserve price for a second-price auction poses a statistical question about the revenue a decision rule will earn on future observations \citep{reserve}. A guarantee on revenue earned from future draws under a given law of bids must be revisited if announcing the learning rule changes that law.

Ethereum faces a related difficulty when the demand for block space changes faster than participants can learn it. Under EIP-1559 a posted base fee is updated from observed gas use \citep{eip}. Let $T$ be target utilization, $g_t\in[0,2T]$ the gas used, and $b_t>0$ the base fee. Ignoring integer rounding and the minimum increment, the proportional update with step $0<d<1$ is
\begin{equation}\label{eq:eip}
  b_{t+1}=b_t(1+d x_t),\qquad x_t=g_t/T-1 .
\end{equation}
The specification uses $d=1/8$. \citet{dynamics} study when feedback through demand makes the base fee converge and how larger steps can produce chaotic dynamics. A separate issue is how much capacity the system uses in the long run.

A short derivation explains the distinction behind \citet[Thm.~1]{chaos}. Write $\bar x_N=N^{-1}\sum_{t=1}^N x_t$ and $a_N=N^{-1}\log(b_{N+1}/b_1)$. The chord and tangent bounds on the concave function $\log(1+dx)$ for $x\in[-1,1]$ give
\begin{equation}\label{eq:chord}
 \frac{1-\bar x_N}{2}\log(1-d)+\frac{1+\bar x_N}{2}\log(1+d)
 \ \leq\ a_N\ \leq\ d\bar x_N .
\end{equation}
The middle expression telescopes under~\eqref{eq:eip}. If $a_N\to0$, as happens when fees stay bounded above and away from zero, the normalized time-average utilization $\bar g_N/T=1+\bar x_N$ satisfies
\begin{equation}\label{eq:bound}
 1\leq\liminf_{N\to\infty}\frac{\bar g_N}{T}
 \leq\limsup_{N\to\infty}\frac{\bar g_N}{T}
 \leq \frac{2\log(1/(1-d))}{\log((1+d)/(1-d))}.
\end{equation}
At $d=1/8$ the upper bound is about $1.063$. The calculation makes the assumption on the fee path explicit. It applies to the idealized recurrence and does not establish that actual strategic demand will generate such a path. Nor does a near-target time average place a tight bound on the delay experienced by a user arriving at a particular date.

\subsection{Learning payments for information}

What an institution needs to learn may be how its participants form beliefs about one another \citep{adaptive}. An elicitation rule that is inexpensive for one belief matrix can violate incentive constraints for another. A designer can use the reports gathered so far to construct a set of plausible beliefs and require the next payment rule to work throughout that set. This makes the distinction in Proposition~\ref{prop:tv} operational. Shrinking the set removes constraints and can reduce the transfers needed to maintain truthful reporting. Minimizing expected payments and minimizing the largest payment are different objectives, even when they share a feasible set.

The adaptive mechanism of \citet[Thm.~4.2]{adaptive} uses a warm start with access to ground truth and updates payments in epochs. With the specified information conditions, including invertibility, and risk-neutral myopic agents, the analysis gives a high-probability guarantee of truthfulness across rounds and an expected payment regret bound of order $\widetilde O(N\sqrt{H})$ under the stated success event, for $N$ agents and horizon $H$. Here the incentive guarantee helps justify using the data for learning. The cost of acquiring reliable initial data and the duration of participation matter to an application.

Consider a DeAI market that pays raters to evaluate model outputs. A change in the model can make an old calibration set unrepresentative. Even with the model fixed, contributors who know that payments are recalibrated from past agreement may care how hard the task looks. A rule that updates a price from yesterday's demand and one that updates a score from yesterday's labels thus share a question. How much influence does one report have on the terms the same person will face tomorrow?

\subsection{The value of influencing an update}

For a patient agent, let $G_t(d)$ denote the current expected payoff advantage of the prescribed action over a deviation $d$ at the same history. Suppose the deviation changes the distribution of the next public state from $P_t$ to $Q_t$. With fixed subsequent play, discount factor $\beta$, and continuation value $W$ depending only on that state, the one-step constraint is
\begin{equation}\label{eq:future}
 G_t(d)\ \geq\ \beta\bigl(\E_{Q_t}W-\E_{P_t}W\bigr).
\end{equation}
For bounded $W$ the right-hand side is at most $\beta(\sup W-\inf W)\TV(P_t,Q_t)$. The payment range that made evidence useful in Appendix~\ref{sec:information} has a counterpart here. A large range of continuation values gives an agent more reason to influence the future. If the update is deterministic and adjacent histories induce distinct states, total variation can equal one even for nearby states. A finer guarantee would have to control how much the continuation value changes between them. Equation~\eqref{eq:future} isolates the missing comparison when moving from myopic to patient agents. A repeated-game guarantee would also require specifying subsequent behavior and profitable deviations at later histories.

For a challenger in Section~\ref{sec:proof}, delay can be just as consequential as the eventual price. Even if average utilization remains near target, a burst of demand may put the last admissible block beyond a monitor's budget. The relevant object for that contract is the probability of inclusion before expiration conditional on a discrepancy, especially when congestion and the value at stake move together.

\section{Information aggregation, voting, and consensus}\label{sec:vote}

An institution can invite more people to participate and still obtain very little new information. It matters who expects to be pivotal, whether participants draw on the same sources, and whether they have reason to coordinate on a common decision. A group trying to learn a fact and a group trying to agree on a history face different problems even when both use votes.

\subsection{Pivotality enters twice}

Consider first a binary common-interest decision. A juror receives a private signal and benefits if the group chooses correctly. With an odd number of jurors, compulsory binary votes and majority rule, a change in her vote affects the outcome only when the remaining votes are tied. The appropriate posterior for the choice of vote therefore conditions on both her signal and the event of a tie. \citet{jury} show why voting according to the signal alone can fail to be a best response even when preferences over correct outcomes coincide.

Before she sees the signal the same juror may have to pay for it. Write $H_i$ for the event that her vote matters. Suppose her acquisition choice is private, leaves the votes of others unchanged, and yields no direct benefit outside the collective decision. Normalize the utility of a correct decision to one and that of an incorrect decision to zero. Her gross expected gain from acquiring information is then at most $\Prob(H_i)$. Conditional on being pivotal the most she can gain is one, and in all other cases the two outcomes coincide. This simple upper bound already rules out voluntary acquisition at a fixed cost $c$ when $\Prob(H_i)<c$.

The two uses of pivotality point in different directions. The event can be highly informative conditional on occurring and yet too rare to justify learning anything in advance. In the committee design problem of \citet[Props.~1--2]{committee}, the marginal value of another signal determines whether the Bayesian decision rule can be implemented with costly acquisition. Under their conditions it can be optimal ex ante to commit to a rule that sometimes uses the realized signals inefficiently. A designer who could costlessly revise the rule after the reports arrived would have an incentive to undo precisely the commitment that induced people to become informed.

\subsection{How many independent judgments remain?}

\citet[Thm.~3]{scaling} analyze the election of block producers by approval voting. For $m$ candidates and $n$ independent voters, suppose a sufficiently large set of honest candidates has a uniform advantage of at least $\delta>0$ in approval probabilities over dishonest candidates. In the paper's model the probability of missing the required honesty threshold is bounded above by
\begin{equation}\label{eq:committee}
  2m^2\exp(-n\delta^2/2).
\end{equation}
This result shows how a small but persistent informational advantage can suffice. It also isolates the economic question that arises when attention is costly. If the advantage becomes $\delta_n$, the bound vanishes when $n\delta_n^2/2-2\log m\to+\infty$. With fixed $m$ and $\delta_n$ of order $n^{-1/2}$ the bound no longer establishes consistency. Failure of this sufficient condition alone says nothing conclusive about the true probability of success.

The independence assumption deserves equal attention. As a limiting comparison, suppose $n$ voters copy the decisions of $r$ independent sources in equal-sized groups. With common tie breaking, the candidate ranking by approval count is then the ranking produced by those $r$ sources. Duplicating every source equally often leaves the election unchanged. If the hypotheses behind~\eqref{eq:committee} hold at the source level, the relevant exponent in this comparison involves $r$. There is no universal substitution of an estimated source count for $n$ under arbitrary dependence.

The calculation assumes votes are counted as cast. The omission problem addressed by Iniva in Section~\ref{sec:allocation} concerns whether a vote reaches the aggregate at all. Reliable delivery and an informative vote complement one another. If aggregators can selectively omit votes, the probability that a costly investigation will matter to the final outcome changes as well.

\paragraph{A question for multi-agent systems.}
Several agents may consult a common model because its marginal cost is low. If an additional agent is meant to supply information, a relevant counterfactual is the distribution of her decision conditional on the information already in the group. The gain from admitting her can be small even when she is individually accurate. Conversely, a less accurate but differently informed agent may change the group's decision on precisely the events where the others fail. Whether it is worthwhile to supply that information depends on the payment or influence attached to those events. There are two distinct questions here. Who can instruct the agents to act differently, and what could they learn independently if so instructed? Common ownership and common information give different reasons for apparently autonomous agents to move together.

\subsection{Representation, turnout and effective control}

In collective choice, an individual can be represented without casting a vote herself. Using records of delegation and voting in Ethereum-based organizations, \citet[Table~2]{liquid} find that smaller holders are more likely to delegate and that delegated weight is concentrated. In their observations for Compound, the five largest delegates account for $13.80\%$ of tokens in circulation and $59.51\%$ of tokens voted. The difference is economically large even though both measures describe the very same delegates. How much additional weight they \emph{caused} to be represented depends on how their constituents would have voted in the absence of delegation.

This last qualification applies to the interpretation of concentration more generally. If those who delegate would otherwise abstain, more interests may be represented by fewer people. If they would otherwise have made independent judgments, an identical distribution of delegated votes may reflect a loss of independent information. The counterfactual participation decision determines which interpretation is warranted.

\subsection{The value of a right that is never exercised}\label{sec:option}

One way to see what participation records omit is to ask how a delegate would behave if her appointment were irrevocable. Consider a one-period delegation. The delegate chooses between following a mandate and departing from it for a private gain $g>0$. The holder observes this choice before implementation and can reverse a departure at cost $k$. Let $L>0$ be her loss from an unreversed departure. Reversal restores the mandated outcome and leaves the delegate with payoff $-f<0$ relative to compliance. There is no benefit to reversing compliance.

If $k<L$, reversal is credible, so the delegate complies. If $k>L$, the delegate departs. With irrevocable delegation she also departs. For $k<L$ the holder therefore gains $L$ from retaining the right in this comparison, and never exercises it. An observer who sees the same compliant decision by a delegate whose own preferences favor compliance would assign the same intervention frequency to a right worth zero. The difference lies in the response to a change in control.

This calculation deliberately assumes the holder sees the choice in time. If observation is costly and the holder cannot commit to monitor, certain compliance eliminates her reason to pay attention. What looked like an effective right of intervention becomes subject to precisely the incentive problem in Section~\ref{sec:flags}. Whether a holder can revoke a mandate in time depends on how she learns that she has reason to do so.

\subsection{Paying for continuity and coordinating on a history}

Agreement on a ledger raises a different question. Can a participant rely on the same history being recognized tomorrow? In a system with free entry, a high reward for performing a service can attract enough resources to exhaust the rents from providing it. That observation concerns the return to joining. A separate comparison asks what a coalition could gain by redirecting those resources. In the proof-of-work setting of \citet{budish}, combining a free-entry condition with the incentive constraint against a majority deviation links the recurring cost of maintaining the system to the value available from a one-time departure. The comparison is particularly demanding when the resources can be rented or repurposed and the relevant cost is the flow cost over the period of the deviation. If a departure destroys the value of specialized capital, the capital loss also enters the constraint. The distinction matters for how the cost of sustaining an institution scales with the value entrusted to it.

Even when participants have no interest in overturning a decision, each one's willingness to build on it depends on what she expects the others to do. In the stochastic game of \citet{forks}, continuing the longest chain supports a fork-free Markov perfect equilibrium. Temporary disagreement can arise through coordination even with atomistic miners. In a construction where miners take account of their individual influence, rewards attached to earlier work can sustain persistent disagreement. A common history gives people reasons to coordinate, but it can also give them different stakes in which history survives.

Together these analyses separate the cost of making a departure unattractive from the problem of selecting a common continuation. A recurring payment can affect both. The first comparison asks how much a deviation costs at today's prices. The second asks how much of today's income each participant expects to retain under tomorrow's decisions.

\section{What can we learn from the distribution we observe?}\label{sec:discussion}

Two institutions may induce the same exercise of authority for quite different reasons. In Section~\ref{sec:option} the unexercised right to intervene was sometimes decisive. In Section~\ref{sec:flags} a monitor who never raises an objection might have checked every claim or none at all. A comparison in the first case could vary the cost of intervening. In the second it could vary the information available to the monitor on valid claims. Both comparisons concern a part of the institution that is hard to see when it works well.

\subsection{The demand for intermediaries}

Suppose an institution succeeds in giving everyone the opportunity to participate on their own behalf. What would we expect them to do with it? If forming an informed opinion is costly, a person may reasonably prefer to rely on someone who has already formed one. If income from participating alone is uncertain, people may prefer to pool their resources. Both choices can be individually attractive even when their consequences for the group are quite different.

There can be a social gain from entrusting a task to one person. If several creditors would otherwise incur the same cost to monitor a borrower, delegating the task saves duplication. The difficulty is to give the intermediary an incentive to monitor on their behalf. In the model of \citet{diamond}, diversification across independent loans lowers the cost per loan of providing these incentives. The physical work of monitoring a particular borrower can remain just as costly. Scale economizes on the cost of delegation itself.

A related demand for intermediation arises even when a participant could perform the entire task alone. In the mining model of \citet{pools}, risk-averse miners can divide their computing power among pools. With frictionless diversification the distribution of pool sizes need not determine the risk sharing that miners can achieve. In the presence of passive mining capacity, large pools internalize more of the effect that attracting additional capacity has on their existing returns. They charge higher fees and attract smaller proportional inflows. The advantage of pooling over working alone and the advantage of joining an already large pool are different comparisons. Inferring a tendency toward monopoly from the first would miss the second.

Neither calculation gives a reason to transfer every right to the intermediary. Sharing income from work, choosing which work to perform, and deciding when to change providers can in principle be separated. An economically important design question is which rights must be bundled to realize the gains from delegation. Separating them can also be costly if the operator can no longer observe enough to price the service or enforce contributions.

\subsection{Where the welfare comparisons turn}

\paragraph{Commitment and information.}
A bidder benefits from a credible restriction on what the seller can do after learning her bid. A committee member who is considering whether to acquire information can benefit from an analogous restriction on what the designer can do after learning everyone's signals. The seller would like to use the additional information to increase revenue. The committee designer may want to use it to increase the probability of a correct decision. The latter objective can be shared by every voter. Even then, relinquishing discretion ex ante can improve the outcome because information acquisition precedes the exercise of discretion \citep{credible,committee}. The conflict can arise between two decision dates even when there is no conflict between two people.

\paragraph{Evidence and independence.}
One can pay for an informative report by comparing it with another report, or pay a monitor using evidence tied to its own identity. In either case the economic value of another participant depends on what she can obtain from an existing one. Sharing a fact that was expensive to discover may save socially wasteful duplication. The same saving may eliminate independent checks on the first discovery. To decide whether copying is desirable, one must specify which loss would survive a common mistake and what an independent investigation could have detected \citep{itt,diligence,scaling}.

\paragraph{Scale and strategic influence.}
A large population can reduce an individual's ability to affect a price \citep{yao}. It can also reduce an individual's return to acquiring information before a vote \citep{committee}. These observations are compatible. The designer may want an agent to have little influence on the terms she faces, yet substantial influence on the collective decision when she has valuable information. Giving her a separate transfer contingent on evidence is one way to distinguish these effects. Whether it works depends on which evidence remains available when everyone follows the proposed rule.

\paragraph{The right to change one's mind.}
The value of control over an asset depends in part on the terms available if bargaining breaks down \citep{ownership}. The value of a delegated vote similarly depends on how readily its holder can withdraw it. In both cases the alternative available in a disagreement affects behavior before disagreement arises. The analogy has a limit. A single holder can reclaim a vote, but changing a collective outcome may require many holders to act together. The individual option can be cheap to exercise and collectively ineffective. Table~\ref{tab:comparisons} suggests ways to investigate this and related ambiguities.

\begin{table}[t]
\caption{Interpreting observed behavior. The last column proposes comparisons that could help distinguish the explanations in the middle column. A causal estimate would also require a source of exogenous variation.}
\label{tab:comparisons}
\centering\tabstyle
\begin{tabularx}{\linewidth}{@{}L{.21\linewidth}YY@{}}
\toprule
\textbf{Observation} & \textbf{Competing explanations} & \textbf{What to measure or vary}\\
\midrule
Few mandates are withdrawn & Delegates share the holders' preferences, respond to the threat of recall, or face holders unable to intervene. & Vary the notice period before a decision takes effect. Track changes in proposals as well as withdrawals.\\
Few successful disputes & Monitoring deters errors, or errors pass unnoticed. & Audit a random sample of accepted outputs. Record missed errors and the cost of detecting them.\\
Broad agreement & Separate observations support the same decision, or many reports share a source. & Hold the task fixed and vary access to a shared source. Measure how often an additional source corrects a joint error.\\
A rising share of votes cast by delegates & Previously inactive holders gain representation, or active voters give up direct participation. & Follow the same holders across a change in delegation costs. Keep beneficial ownership separate from votes cast.\\
Stable average utilization & The state converges, or large deviations offset one another. & Record individual delays, the path of fees, and the effect of a report on subsequent payments.\\
\bottomrule
\end{tabularx}
\end{table}

\subsection{Open questions}

\paragraph{How much authority has to travel with a service?}
Fix a service for which a common provider has a cost advantage. Which decisions must its clients give up to realize that advantage? One could compare the attainable surplus when they delegate production alone, when they also delegate selection of the inputs, and when they retain a right to switch providers after observing an intended decision. The cost of preserving that last right includes the cost of keeping an alternative provider able to serve them. Who would pay for that capacity if its main contribution were to discipline the incumbent?

\paragraph{Can an institution afford independent participation?}
Fix a target probability of detecting an error and a bound on an individual payment. Compare the minimum expected expenditure when monitors can buy a shared assessment with the expenditure when their information sources must be independent. The comparison should include the costs of entry and of producing the shared assessment. A design that pays for a distinct proof per identity can be evaluated by the number of distinct investigations it induces. A natural first question is whether that number remains bounded away from one as the cost of copying approaches zero. The answer should depend on whether an individual can profit from discovering a mistake in the common source.

\paragraph{How much commitment does an adaptive rule need?}
Suppose an elicitation mechanism updates estimates of beliefs while agents can return. One can delay the use of a report, limit its influence on the reporter's own future transfers, or condition the update on reports from others. The problem is to quantify the loss in statistical efficiency required to keep the continuation term in~\eqref{eq:future} below the current incentive margin. A useful benchmark would compare the cost of this restriction with the value of learning the beliefs more quickly. If agents can operate several identities, excluding one's own report from an update may leave one's influence essentially unchanged.

\paragraph{Who chooses what counts as an improvement?}
A buyer can commit to a test set before seeing the suppliers' contributions. She may still have chosen a population on which her preferred sources do well. Suppose the people who will use the model can influence the choice of test distribution. How should a data market aggregate their judgments when some users also supply training data? The challenge is to give future users a voice while limiting any one supplier's influence over the criterion that determines her own compensation.

\section{Conclusion}

We began with the possibility that people who value the freedom to choose might all choose to rely on the same person. There is no contradiction in that outcome. The difficult question is what would happen if, one day, they had reason to choose differently.

Part of the answer lies in the rights they retain. Another part lies in what they will have found it worthwhile to learn, which alternatives they will have kept available, and whether they will still be able to act together. These are decisions made long before the occasion to exercise a right arises. They are also decisions that the original allocation of authority helps to shape.

This leaves us with a question that seems central to an economics for decentralization. How much is it worth to us to keep a choice open, and who among us will bear the cost, if the very fact that we have this choice makes it unlikely that we will ever need to exercise it?

\clearpage
\appendix
\section{How much can one payment rule accomplish?}\label{sec:information}

How much can a designer gain from knowing the environment before committing to transfers? The binary comparison below follows \citet[Thm.~1]{delegated}. The link to composite testing is developed by \citet{statcontracts}. We give a minimax argument allowing both outcome laws to vary with the environment.

\subsection{Incentives expressed in observable outcomes}

Let $Y$ be a finite set of contractible outcomes. A nonempty finite set $J$ indexes comparisons for a risk-neutral agent. Each $j$ fixes the environment, the information set, others' conduct, and a feasible deviation. Let $P_j$ and $Q_j$ be the laws on $Y$ under compliance and deviation, and $c_j$ the gain from deviating before transfers. Fix all three as we vary the payment rule $t:Y\to[0,B]$. Compliance requires
\begin{equation}\label{eq:transfer}
  \sum_{y\in Y}\bigl(P_j(y)-Q_j(y)\bigr)t(y)\ \geq\ c_j,\qquad j\in J.
\end{equation}
A common shift of payments preserves these comparisons but may affect participation. If the agent supplies a report, $J$ must include feasible deviations in reporting.

\begin{proposition}[A common payment rule]\label{prop:tv}
Let $\Delta(J)$ be the probability simplex over $J$. Write $P_\lambda=\sum_j\lambda_jP_j$ and define $Q_\lambda$ and $c_\lambda$ analogously. The largest uniform slack in~\eqref{eq:transfer} is
\begin{equation}\label{eq:dual}
 \max_{0\leq t\leq B}\min_{j\in J}
   \left\{\langle P_j-Q_j,t\rangle-c_j\right\}
 =\min_{\lambda\in\Delta(J)}
   \left\{ B\,\TV(P_\lambda,Q_\lambda)-c_\lambda\right\},
\end{equation}
where $\TV(P,Q)=\frac12\sum_{y\in Y}|P(y)-Q(y)|$. Thus one rule satisfies all the weak incentive inequalities if and only if $B\,\TV(P_\lambda,Q_\lambda)\geq c_\lambda$ for every $\lambda\in\Delta(J)$.
\end{proposition}

\begin{proof}
For fixed $t$, minimizing over a mixture of comparisons gives the same value as taking the smallest slack. The payoff is affine in each argument and the two domains are compact convex polytopes. The finite minimax theorem, applied to their vertices, allows the minimum and maximum to be interchanged. For fixed $\lambda$, pay $B$ wherever $P_\lambda(y)>Q_\lambda(y)$ and zero elsewhere. This maximizes the weighted sum. The positive differences sum to $\TV(P_\lambda,Q_\lambda)$ because both laws have unit mass. The cost term is independent of $t$.
\end{proof}

The \emph{same} weights mix the two sides of each comparison. The weights certify which constraints are jointly difficult. We need not assume that the agent can select a distribution over environments. If the environment is observed and contractible before payments are chosen, the designer can instead solve a different problem for each environment.

\subsection{What counts as more information?}

\paragraph{Rare events.}
With a single comparison and a favorable binary event whose probability increases by $p$ under inspection, the best transfer advantage is $Bp$. This recovers the bounty calculation of Section~\ref{sec:flags}. If a family of environments admits a common event whose probability increases by at least $\gamma>0$ against \emph{every} specified deviation, paying $B$ on that event gives slack at least $B\gamma-\max_j c_j$. Designing a signal that persists on valid claims can therefore change feasibility even at fixed inspection cost. An event that a lazy agent can reproduce for free fails this test.

\paragraph{A change of sign.}
Let $Y=\{0,1\}$, $c_1=c_2=c>0$, and take $P_1(1)=Q_2(1)=3/4$ and $Q_1(1)=P_2(1)=1/4$. Either comparison alone can be met with $B=2c$. One calls for a higher payment at $1$ and the other for a higher payment at $0$. Equal weights give $P_\lambda=Q_\lambda$, so no finite payment range suffices for the two together. A positive lower bound on the separate distances misses this failure. In peer prediction the analogous issue is compatibility across information structures \citep{limits}. The scoring and report restrictions of that problem require their own characterization.

\paragraph{What a proof can change.}
If the payment record is a randomized function of an existing observation, given by the same stochastic matrix $K$ in all comparisons, then $\TV(P_\lambda K,Q_\lambda K)\leq\TV(P_\lambda,Q_\lambda)$. Indeed, any rule on the new record can be simulated in expectation on the old one. A cryptographic proof can nevertheless be useful because the old observation may have been private, too expensive to check publicly, or subject to alteration. In that case a proof changes what can be enforced or which deviations are feasible. It can also lower the cost of producing the record. These are distinct ways to change~\eqref{eq:transfer}.

\paragraph{Scope.}
The comparison concerns one agent and fixed alternatives. If payments affect entry, collusion or the information supplied by peers, the outcome laws must be derived anew. Feasibility for each agent in isolation does not imply joint budget feasibility or equilibrium selection.

\clearpage
\bibliographystyle{e4d}
\bibliography{markets,evidence,collective,context,authority,participation,institutions,blockspace,data,deai,applications}
\end{document}